\documentclass[10pt,openany,a4paper]{article}

\usepackage[paperheight=297mm,paperwidth=210mm,top=20mm,bottom=20mm,right=20mm,left=20mm,heightrounded]{geometry}

\usepackage{cmap}
\usepackage[T2A]{fontenc}
\usepackage[utf8]{inputenc}
\usepackage[english]{babel}

\usepackage{xr}
\usepackage{epigraph}
\usepackage{indentfirst}
\usepackage{latexsym}
\usepackage{amsfonts}
\usepackage{amsmath}
\usepackage{amssymb}

\usepackage[title]{appendix}

\usepackage{wasysym}

\newcommand{\be}{\begin{equation}}
\newcommand{\ee}{\end{equation}}
\newcommand{\bean}{\begin{eqnarray*}}
\newcommand{\eean}{\end{eqnarray*}}
\newcommand{\bea}{\begin{eqnarray}}
\newcommand{\eea}{\end{eqnarray}}

\newcommand{\diag}{\operatorname{diag}}
\newcommand{\tr}{\operatorname{tr}}

\newcommand{\I}{{\mathrm i}} % мнимая единица

\newcommand{\p}{\partial}

\usepackage[pdftex,unicode=true,bookmarks=true]{hyperref} %%% ++

\newcommand{\affil}[1]{\\ #1}

\title{Quantization of electric charge\\ and electrostrong interaction}
\author{M. G. Ivanov\affil{L.D. Landau Department of Theoretical Physics,\\Moscow Institute of Physics and Technology}\thanks{Ivanov, Mikhail Gennadievich. e-mail: {\tt \href{mailto:ivanov.mg@phystech.su}{ivanov.mg@phystech.su}.\\
			The paper in the author’s personal repository:  
			part 1
			\url{https://mgivanov.ru/arx/2026-12-2},
			part 2 \url{https://mgivanov.ru/arx/2026-12-3}  
		} }}
\date{December 30, 2026}

\begin{document}

\maketitle

\begin{abstract}
	The kinematics of the standard model of particle physics has been constructed, in which the quantization of electric charge and fractional charges are obtained automatically.
	The gauge group of the standard model, $\mathrm{SU}(3)\times\mathrm{SU}(2)\times\mathrm{U}(1)$, naturally arises from the gauge group U(3), which describes the electrostrong interaction.
\end{abstract}

\tableofcontents

\newpage

\epigraph{Good kinematics needs no dynamics.}
{Dreams of an ideal theory}

\section{Introduction}

As was shown in the previous paper \cite{Ivanov2026q}, the quantization of electric charge can be considered as a consequence of the discreteness of the charge indices of complex fields, and the electric charge in units of $e/3$ is the difference between the number of upper and lower charge indices of the complex field.
	The quantization of electric charges through the discreteness of charge indices was also postulated by H.~Gomes within the framework of \textit{geometry first} approach \cite{Gomes2026}.
	Since the electromagnetic field is described by only part of the components of the gauge field of the Standard Model of particle physics (SM) $\mathrm{SU}(3)\times\mathrm{SU}(2)\times\mathrm{U}(1)$, the charge indices indicate the transformation properties of the fields with respect to this larger gauge group.
	In this article, we will focus on the charge indices to study the SM fields and construct kinematics for them that takes these properties into account.
	The quantization of fractional electric charges turned out to be so closely linked to the strong interaction that we use the term \textit{electrostrong interaction} for the interaction with the U(3) gauge group. The electroweak interaction also finds its place in this context, so we are not denying the achievements of the Standard Model; we are just looking at them from a different perspective.

In this paper, we will describe one generation of quarks and leptons.
	Formally, to describe several generations, an additional index numbering the generations can be added.
	A consistent description of all three generations of quarks and leptons within the proposed framework will be discussed in the next article.

The arguments presented do not require use of second quantization. From the perspective of quantum field theory (QFT), this consideration can be considered classical (in the same sense in which, in QFT, the Dirac and Klein–Fock–Gordon equations are sometimes considered classical before second quantization).

\section{Electric charge as the valence of a tensor in the fiber}

The covariant derivative of an object with valence (2,1), written in the spirit of general relativity (GR), has the following form:
\be\label{gre-style}
\nabla_j T^{ab}{}_c=\p_j  T^{ab}{}_c
+(\Gamma^a_d)_j T^{db}{}_c
+(\Gamma^b_d)_j T^{ad}{}_c
-(\Gamma^d_c)_j T^{ab}{}_d.
\ee
Here, $j$ is a coordinate index, and $a,b,c,d$ are group indices.
	In general relativity, in the coordinate basis, coordinate and group indices are not distinguished, while in the tetrad formalism, group indices are tetrad indices.

The covariant derivative of an object with valence (2,1), written in gauge theory, has the following form (obtained from \eqref{gre-style} by replacing $\Gamma\to-\I A$, with the gauge field defined in such a way that the coupling constants do not appear in the covariant derivatives but instead enter the kinetic term for the gauge field in the action):
\be\label{ct-style}
\nabla_j \varphi^{ab}{}_c=\p_j  \varphi^{ab}{}_c
-\I (A^a_d)_j \varphi^{db}{}_c
-\I (A^b_d)_j \varphi^{ad}{}_c
+\I (A^d_c)_j \varphi^{ab}{}_d.
\ee
Here, $j$ is a coordinate index, and $a,b,c,d$ are group indices.
	For gauge theories, the group indices run through a number of values corresponding to the dimension of the vector representation.

For a compact Lie group \(G\), we can take any faithful linear representation \(V\)
	(call it the vector representation) and the conjugate representation \(\bar V\)
	(call it the covector representation); then every finite-dimensional representation
	is contained in some tensor product of representations of the form
	\((V\otimes\cdots\otimes V)\otimes(\bar V\otimes\cdots\otimes\bar V)\)
	\cite{Broker1985}.
	Therefore, any linear representation of \(G\) can be represented by a tensor
	of valence \((p,q)\), and the covariant derivative for such a representation can
	be expressed in terms of the connection coefficients for the representation \(V\)
	by a formula analogous to \eqref{ct-style}.

	{E.g., any finite-dimensional irreducible complex representation of the group SU(3) can be realized as a representation on the space of tensors of valence $(p,q)$ with respect to transformations from the matrix group SU(3).
		\[
		T^{\prime a_1\dots a_p}{}_{b_1\dots b_q}
		=U^{a_1}{}_{c_1}\dots U^{a_p}{}_{c_p} 
		T^{c_1\dots c_p}{}_{d_1\dots d_q}
		(U^{-1})^{d_1}{}_{b_1} \dots (U^{-1})^{d_q}{}_{b_q},\quad
		\dim U=3,~~U^{-1}=U^\dagger,~~\det U=1.
		\]
		The tensors must be traceless (the contraction of any upper index with any lower index is zero) and fully symmetric with respect to all upper indices and separately with respect to all lower indices.
	}

In the case of the group U(1), the group indices take on only one value, which is why such \textit{charge indices} are usually omitted. However, we do not omit one‑dimensional indices; we denote them by the symbol ``$\bullet$'':
\be\label{ct-1d}
\nabla_j \varphi^{\bullet\bullet}{}_\bullet=\p_j  \varphi^{\bullet\bullet}{}_\bullet
-\I (A^\bullet_\bullet)_j \varphi^{\bullet\bullet}{}_\bullet
-\I (A^\bullet_\bullet)_j \varphi^{\bullet\bullet}{}_\bullet
+\I (A^\bullet_\bullet)_j \varphi^{\bullet\bullet}{}_\bullet.
\ee
As we can see from \eqref{ct-1d}, for the case of a one‑dimensional group, it is not the total number of group indices that matters, but the difference between the number of upper indices and the number of lower indices — that is, a pair consisting of an upper and a lower index can be reduced. This holds not only for covariant derivatives but also for the transformation properties with respect to a change of basis in a one‑dimensional fiber. 
	It can be said that for each pair of an upper and a lower index, a contraction is automatically performed, which removes this pair of indices without changing the components of the object (the contraction in the one‑dimensional case consists of a single term).
	After this contraction, equation \eqref{ct-1d} is rewritten as
\be\label{ct-1dr1}
\nabla_j \varphi^\bullet=\p_j  \varphi^\bullet-\I A_j \varphi^\bullet.
\ee
Similarly
\be
\nabla_j \varphi^{\bullet\bullet}=\p_j  \varphi^{\bullet\bullet}-2\I A_j \varphi^{\bullet\bullet},\qquad
\nabla_j \varphi_\bullet=\p_j  \varphi_\bullet+\I A_j \varphi_\bullet,\qquad
\nabla_j \varphi_{\bullet\bullet}=\p_j  \varphi_{\bullet\bullet}+2\I A_j \varphi_{\bullet\bullet}.
\ee
If $q_\varphi$ is the difference between the number of upper and lower charge indices of the field $\varphi$, then $q_\varphi$ acts as electric charge:
\be\label{ct-1drq}
\nabla_j \varphi=\p_j  \varphi-\I q_\varphi A_j \varphi.
\ee
We can see that now the valence, according to the one‑dimensional indices, gives an electric charge: the upper indices correspond to a positive charge, and the lower ones to a negative charge. Complex conjugation lowers the upper indices and raises the lower ones, changing the sign of the charge; the product of complex fields, as a tensor product, combines the indices of the factors and sums the charges.
	The covector potential $(A^\bullet_\bullet)_j=A_j$ carries no electric charge.

Taking into account the fractional charges of quarks, the unit of charge is $e/3$.

\textit{The charge must be an integer, because the difference between the number of upper and lower group indices in the field is an integer. An integer charge defines a unitary irreducible representation of the group U(1).}

If arbitrary fractional charges are allowed, then the charge will define an irreducible unitary representation of the additive group $\mathbb{R}$, which is the universal covering group of U(1).

\section{Fractional charges of quarks and the U(3) group}
Each upper charge index $\bullet$ corresponds to a charge of $+\tfrac13$, and each lower index corresponds to a charge of $-\tfrac13$.

Let us examine the charge indices carried by quarks and leptons, using the first generation as an example:
\bean
u^{\bullet\bullet}&\quad& 
\bar u_{\bullet\bullet},\\
d_{\bullet},&\quad& 
\bar d^{\bullet},\\
\nu,&\quad& 
\bar \nu,\\
e_{\bullet\bullet\bullet},&\quad& 
\bar e^{\bullet\bullet\bullet}.
\eean
If you look at the index structure of the pairs $(u,d)$, $(\bar d,\bar u)$, $(\nu,e)$, $(\bar e,\bar\nu)$, it may seem that within each pair, the components are connected through Hodge duality in three‑dimensional space. But the charge indices are one‑dimensional not three‑dimensional. We will try to bypass this contradiction.

The U(1) gauge group in the Standard Model of particle physics (SM) arises as a subgroup of the $\mathrm{U}(1)\times\mathrm{SU}(2)\times\mathrm{SU}(3)$ group, so that the charge index is related to the group index of some greater group. 
Let us assume that the charge index is part of a multi‑index of the form $A=(\bullet,a)$, where the index $a$ is three‑dimensional.
	In order for it to be an actual multi-index, that is, in order for the charge index $\bullet$ to be separated from $a$, it is necessary that the group has the structure of a direct product $\mathrm{U}(1)\times G$ \textit{or factor groups from such a product over some discrete group}.
	At the same time, knowledge of the electric charge of a particle makes it possible to determine the difference in the number of upper and lower multiindices.

So far, we only know the difference in the number of upper and lower indices, but to use the Hodge duality, we assume that for each particle, all group indices are either upper or lower, and the field is completely antisymmetric with respect to the permutation of group indices.
	This is the simplest option; we’ll try more complex ones if this one doesn’t work.

Let’s consider what set of indices each of the elementary particles (quarks and leptons) and antiparticles of the same generation carries. (We are not yet considering spinor indices.)
\bean
  u^{AB}=u^{\bullet a\bullet b}&\quad& 
  \bar u_{AB}=\bar u_{\bullet a\bullet b},\\
  d_{C}=d_{\bullet c},&\quad& 
  \bar d^C=\bar d^{\bullet c},\\
  \nu,&\quad& 
  \bar \nu
 \text{~~~~There are no indices (Does it coincide with the antiparticle?)},\\%en
  e_{ABC}=e_{\bullet a\bullet b\bullet c},&\quad& 
  \bar e^{ABC}=\bar e^{\bullet a\bullet b\bullet c}.
\eean
The composition of the indices of the $u$ and $d$ quarks looks different.
	These quarks should be symmetric up to charges (with respect to SU(2) symmetry).
	A suitable symmetry appears if we assume that the indices $a,b,c$ are three‑dimensional, and the $u$-quark and the electron are antisymmetric with respect to the indices $a,b,c$:
\[
u^{\bullet a\bullet b}=-u^{\bullet b\bullet a},\quad
e^{\bullet a\bullet b\bullet c}=-e^{\bullet b\bullet a\bullet c}
=-e^{\bullet a\bullet c\bullet b}=-e^{\bullet c\bullet b\bullet a}.
\]
In this case, the $u$ and $d$ quarks each have three color polarizations, and the two upper indices $a, b$ are transformed into a single lower index $c$ via the Hodge duality $*$ in some three‑dimensional space (see Appendix \ref{sec-dualnost}). The electron, like the neutrino, is a scalar with respect to the indices $a, b, c$.
\bean
(*u)^{\bullet\bullet}_c=\tfrac12\varepsilon_{abc}u^{\bullet a\bullet b},&\quad& 
(*^{-1}\bar u)_{\bullet\bullet}^c=\tfrac12\varepsilon^{abc}\bar u_{\bullet a\bullet b},\\
(*^{-1}d)_{\bullet}^{ab}=\varepsilon^{abc}d_{\bullet c},&\quad& 
(*d)^{\bullet}_{ab}=\varepsilon_{abc}d^{\bullet c},\\
(*\nu)_{abc}=\varepsilon_{abc}\nu,&\quad& 
(*^{-1}\bar \nu)^{abc}=\varepsilon^{abc}\bar\nu,\\
(*^{-1}e)_{\bullet\bullet\bullet}=\tfrac16\varepsilon^{abc}e_{\bullet a\bullet b\bullet c},&\quad& 
(*^{-1}\bar e)^{\bullet\bullet\bullet}=\tfrac16\varepsilon_{abc}\bar e^{\bullet a\bullet b\bullet c}.
\eean

For Hodge duality to be a symmetry, it is necessary that the three‑dimensional indices $a,b,c$ allow only transformations with a unit determinant. At the same time, it is desirable for the matrices to be complex (we are transforming the wave function) and unitary (the norm must be preserved), which means that the indices $a,b,c$ correspond to the SU(3) group in the three‑dimensional complex representation.
	The original multi‑indices $A=(\bullet,a)$, $B=(\bullet,b)$ are also three‑dimensional, but they correspond to the group\footnote{Even if we take the gauge group $\mathrm{SU}(3)\times\mathrm{U}(1)$, it will still act on the fields as the U(3) group.
		
		The electrostrong group U(3) considered below should not be confused with the group of approximate U(3) symmetries of three light quarks, introduced in 1964 in the works \cite{marshak1964, okubo1964}; nevertheless, some conclusions (quantization of charge and baryon number) turn out to be similar. This is probably due to the properties of the U(3) group itself, which are independent of its realization.}
	U(3)=SU(3)$\times$U(1)$/\mathbb{Z}_3$.

We call the indices $a, b, c$ \textit{color indices}.
%	, and the one‑dimensional indices $\bullet$ \textit{charge indices}.

For the group $\mathrm{SU}(3)\times\mathrm{U}(1)$, the charge and color indices could be separated without any reservations, because the elements of the groups SU(3) and U(1) are uniquely reconstructed from an element $\mathrm{SU}(3)\times\mathrm{U}(1)$.
	For the group $\mathrm{U}(3)=\mathrm{SU}(3)\times\mathrm{U}(1)/\mathbb{Z}_3$, the uniqueness is violated. For $g\in\mathrm{U}(3)$, we obtain $\sqrt[3]{\det g}\in\mathrm{U}(1)$ and $g/\sqrt[3]{\det g}\in\mathrm{SU}(3)$. The cube root of a non‑zero number has three different values, so the representation of an element of the group U(3) in terms of elements of U(1) and SU(3) can be carried out in three different ways. \textit{We will carry out such a decomposition in an arbitrary way, but we will consider only the results that do not depend on the choice of the decomposition.}

Interestingly, in such a description, \textit{the electron carries color indices}, but it does not participate in the strong interaction, because it transforms under the SU(3) group as a scalar.
	But from this point of view, the more fundamental group U(3), with respect to which the electron is a pseudoscalar, that is, under the action of an element of the group U(3), it is multiplied by its determinant. Unlike the group O(3), where the determinant can take only two values $\pm1$, here the determinant is a phase factor, i.e., an element of the group U(1).
	Thus, the electromagnetic interaction is unified not with the weak interaction, but with the strong interaction, and the primary group turns out to be the group U(3).

Now, if we represent quarks by components of $d$ and $*u$, the set of color indices they have turns out to be the same; similarly, if we represent leptons by components of $\nu$ and $*^{-1}e$, the set of color indices they have turns out to be the same:
\bean
(*u)^{\bullet\bullet}_c,&\quad& 
(*^{-1}\bar u)_{\bullet\bullet}^c,\\
  d_{\bullet c},&\quad&\bar d^{\bullet c},\\
\nu,&\quad& \bar \nu,\\
(*^{-1}e)_{\bullet\bullet\bullet},&\quad& 
(*\bar e)^{\bullet\bullet\bullet}.
\eean

The charge index has been combined into a multi-index with the color index, which is responsible for the SU(3) group and for the strong interaction, while the weak isospin index (for left particles and right antiparticles) is associated with the SU(2) group ``hides somewhere''. However, in the previous entry, the isospin index can also be observed: in an isospin doublet, the upper charge indices indicate isospin up (the upper isospin index is 1, or the lower one is 2), while the lower charge indices indicate isospin down (the upper isospin index is 2, or the lower one is 1).

Now the table of elementary fermions is rewritten as follows:
\bean
q^{1\bullet\bullet}_c=(*u)^{\bullet\bullet}_c,&\quad& 
\bar q_{1\bullet\bullet}^c=(*^{-1}\bar u)_{\bullet\bullet}^c,\\
q^2_{\bullet c}=d_{\bullet c},&\quad&\bar q_2^{\bullet c}=\bar d^{\bullet c},\\
L^1=\nu,&\quad& \bar L_1=\bar \nu,\\
L^2_{\bullet\bullet\bullet}=(*^{-1}e)_{\bullet\bullet\bullet},&\quad& 
\bar L_2^{\bullet\bullet\bullet}=(*\bar e)^{\bullet\bullet\bullet}.
\eean
Here, the upper index 1 or lower 2 means ``isospin up''.

In this notation, we can apply the elements of all three gauge groups U(1), SU(2), and SU(3) to the state.

\section{Quark confinement}

The decomposition of an element of the group U(3) into the product of an element of U(1) and an element of SU(3) is three‑valued, but if the system has an integer charge (a number of charge indices that is a multiple of three), then the action of the group U(1) on it is uniquely defined. For an element of the group SU(3) to act on the system uniquely, it is necessary that the difference between the number of upper and lower color indices be divisible by 3. As we have already seen above, if we lower all the color indices of quarks and raise those of antiquarks using Hodge duality, then each quark will have one lower color index, and each antiquark will have one upper index.
	Thus, the unambiguous action of the elements of the $\mathrm{U}(3)$ group on the charge and color indices requires that the difference between the number of quarks and antiquarks be divisible by 3. This condition simultaneously ensures an integer electric charge and an integer baryon number, i.e., it is the condition of quark confinement.

And once again, as with the condition of charge quantization, it was the condition of uniqueness of the gauge transformation, not of the Lie algebra, that turned out to be important.

Thus, for systems with an integer charge, we can replace the gauge group U(3) with $\mathrm{SU}(3)\times\mathrm{U}(1)$, while for fractional charges, we must use the original gauge group U(3).
	However, for most SM calculations, what matters is not the gauge group itself, but the Lie algebra, which is the same for these two groups.

Baryons are built from three quarks:
\bean
p^{\bullet\bullet\bullet}_{abc}&=&*u^{\bullet\bullet}_a*u^{\bullet\bullet}_b d_{\bullet c},\\
n_{abc}&=&*u^{\bullet\bullet}_a d_{\bullet b} d_{\bullet c},\\
\Delta^{++\bullet\bullet\bullet\bullet\bullet\bullet}_{abc}&=&
\Delta^{++\bullet^6}_{abc}=*u^{\bullet\bullet}_a*u^{\bullet\bullet}_b*u^{\bullet\bullet}_c.
\eean
The product of fermionic variables anticommutes. The product of three quark fields is always symmetric with respect to charge indices (which have only one value), which means it must be antisymmetric with respect to the simultaneous permutation of all other quantum numbers.
	If a system is symmetric with respect to the simultaneous permutation of all quantum numbers except for the color indices, then it automatically turns out to be antisymmetric with respect to the color indices. With respect to the SU(3) group, such a system behaves like a pseudoscalar.

Mesons are built from a quark–antiquark pair:
%\bean
%\pi^{+\bullet a\bullet b\bullet c}&=&u^{\bullet a\bullet b}\bar d^{\bullet c},\\
%\pi^{-}_{\bullet a\bullet b\bullet c}&=&\bar u_{\bullet a\bullet b} d_{\bullet c},\\
%\pi^{0}_{abc}&=&\frac1{\sqrt2}(u^{\bullet\bullet}_a \bar u_{\bullet b\bullet c}-d_{\bullet a}\bar d^\bullet_{bc}).
%\eean
\bean
\pi^{+\bullet\bullet\bullet}&=&*u^{\bullet\bullet}_a\bar d^{\bullet a},\\
\pi^{-}_{\bullet\bullet\bullet}&=&*^{-1}\bar u_{\bullet\bullet}^a d_{\bullet a},\\
\pi^{0}&=&\frac1{\sqrt2}(*u^{\bullet\bullet}_a *^{-1}\bar u_{\bullet\bullet}^a-d_{\bullet a}\bar d^{\bullet a}).
\eean

The strong interaction between hadrons is much weaker than the interaction of quarks within hadrons, so it can be expected that they are practically colorless (pseudoscalar or scalar with respect to the U(3) group).
	Such particles are completely antisymmetric with respect to the permutation of color indices \cite{Griffiths2008},
	and therefore symmetric with respect to the simultaneous permutation of all quantum numbers except for the color indices, or at least close to this state. 
	The ground state of the system usually has the greatest symmetry, so it can be expected that the ground states of all hadrons should be pseudoscalars or scalars with respect to U(3). In this case, there is no strong interaction between them in the first order of perturbation theory, but it can appear in the second order of perturbation theory, that is, a free hadron in the ground state is really colorless, and in the presence of another hadron it can have ``color polarization''.

\section{Fields in terms of the U(3) group}

Above, we compared the notation in terms of the U(3) group with the almost standard notation in terms of the U(1) and SU(3) groups. Now we will rewrite everything consistently using the terms of the U(3) group only.

We do not explicitly indicate electric charges, as they are evident from the indices:
\bean
u^{AB}&\quad& \bar u_{AB},\\
d_{C},&\quad& \bar d^C,\\
\nu,&\quad& \bar \nu,\\
e_{ABC},&\quad& \bar e^{ABC}.
\eean
Baryons are
\bean
  p^{ABC}&=&\sqrt3 u^{[AB}u^{C]D}d_D=\frac1{\sqrt3}(u^{AB}u^{CD}+u^{BC}u^{AD}+u^{CA}u^{BD})d_D,\\
  n&=&u^{AB}d_Ad_B.\\
  \Delta^{[AB][CD][EF]}&=&u^{AB}u^{CD}u^{EF}.
\eean
The $\Delta^{++}$ baryon seems to be a contradiction because it carries 6 upper indices, but in fact, there is no complete antisymmetry among these indices: there is antisymmetry in each pair $AB$, $CD$, $EF$, and there is antisymmetry with respect to the permutation of pairs. This also illustrates that the product of fermionic operators is not an exterior product with respect to the U(3) group.

Mesons are
\bean
  \pi^{ABC}&=&\sqrt3 u^{[AB}\bar d^{C]}=\frac1{\sqrt3}(u^{AB}\bar d^{C}+u^{BC}\bar d^{A}+u^{CA}\bar d^{B}),\\
  \pi_{ABC}&=&\sqrt3\bar u_{[AB} d_{C]}=\frac1{\sqrt3}(\bar u_{AB} d_C+\bar u_{BC} d_A+\bar u_{CA} d_B),\\
  \pi&=&\frac{1}{\sqrt2}(\tfrac12u^{AB}\bar u_{AB}-d_A\bar d^A).
\eean

%\section{Поле Хиггса}

The Higgs field is a scalar complex isospin doublet:
\bean
\phi^1=\phi,&\qquad&
\phi^2=\phi_{ABC}=\phi_{\bullet a\bullet b\bullet c};\\
\bar \phi^1=\bar\phi,&\qquad&
\bar\phi^2=\phi^{ABC}=\phi^{\bullet a\bullet b\bullet c}.
\eean

\section{Quark‑lepton field}

All quark and lepton fields are completely antisymmetric with respect to all group indices; the group indices (\textit{electrostrong indices}) are three‑dimensional: $A,B,C=1,2,3$ and correspond to the gauge group U(3).

Interestingly, all possible valence combinations for a completely antisymmetric tensor were represented in each generation exactly once, with the sole exception that the neutrino and antineutrino have the same (empty) set of group indices.

Thus, the same neutrinos must be the upper component of the isospin doublet for negatively charged leptons and the lower component of the isospin doublet for positively charged leptons. So the Majorana nature of the neutrino forces us to violate spatial parity in the most extreme way; without this, we could imagine a weak interaction acting equally on left‑ and right‑handed helisities.

The issue of CP symmetry violation is currently beyond the scope of our purely kinematic consideration.

Our kinematics requires that all neutrino generations be truly neutral (Majorana), and at the same time requires that only one helicity for particles (which we call the left one) and the opposite helisity for antiparticles participate in the weak symmetry of $\mathrm{SU}(2)_\mathrm{L}$.

This means that for each generation we have one quantized field describing all the quarks, antiquarks, leptons, and antileptons of that generation. (We will consider this in the next article.)
	However, it would be more consistent to combine all the particles of all three generations into a single field.
	To do this, additional quantum numbers should be introduced, and the conclusion about the Majorana nature of the neutrino may change.

\section{Electrostrong interaction}
For strong and electromagnetic interactions, it is convenient to use indices associated with the U(3) group (electrostrong indices), which, for consistency with standard notation, we will expand as multi‑indices of the form $A=(\bullet,a)$.

Let’s start with the covariant derivative for the gauge group U(3).
\be\label{ct-style2}
\nabla_j \varphi^A
=\p_j  \varphi^A
-\I (\mathcal{A}^A_B)_j \varphi^B.
\ee
In terms of multi‑indices we have
\be\label{ct-style3}
\nabla_j \varphi^{\bullet a}
=\p_j  \varphi^{\bullet a}
-\I (\mathcal{A}^{\bullet a}_{\bullet b})_j \varphi^{\bullet b}
=\p_j  \varphi^{\bullet a}
-\I (\mathcal{A}^{a}_{b})_j \varphi^{\bullet b}
\ee
The potential $\mathcal{A}$ has reduced upper and lower charge indices (we will sometimes write them, sometimes not), but the color indices remain, which means that the potential itself does not carry charge (it is invariant under the U(1) group), but it carries color indices, i.e., it transforms according to (1,1) representation of the SU(3) group.
	However, the matrices $\mathcal{A}_j$ themselves belong to the Lie algebra of the U(3) group.
	The algebra $\mathfrak{u}(3)$ consists of 3$\times$3 Hermitian matrices.
	Such a matrix can be divided into a part with a zero trace (the generator of $\mathfrak{su}(3)$) and a matrix proportional to the identity (the generator of $\mathfrak{u}(1)$):
\be\label{electro+strong}
  (\mathcal{A}^a_b)_j=\underbrace{\left\{(\mathcal{A}^a_b)_j-\frac13\delta^a_b (\mathcal{A}^c_c)_j\right\}}_{(G^a_b)_j}
  +\delta^a_b \underbrace{\frac13(\mathcal{A}^c_c)_j}_{(B^\bullet_\bullet)_j}.
\ee
The field $B_j$ is not yet the actual electromagnetic field (the actual electromagnetic field will appear later, when the field $B_j$ mixes with the weak interaction field), but its interaction is determined by the same charge indices as those for the actual electromagnetic field.

In terms of $(G^a_b)_j$ and $(B^\bullet_\bullet)_j$, the covariant derivative for the group U(3) takes the form of an identical covariant derivative for the group $\mathrm{U}(1)\times\mathrm{SU}(3)$:
\be\label{ct-style4}
  \nabla_j \varphi^{\bullet a}
  =\p_j  \varphi^{\bullet a}
   -\I (B^\bullet_\bullet)_j \varphi^{\bullet a}
   -\I (G^a_b)_j \varphi^{\bullet b}.
\ee
In the case of such an ``electrostrong'' field, the constants of the electromagnetic and strong interactions automatically turn out to be equal (when considering the electroweak interaction, the constant of the electromagnetic interaction will change).

\section{Electroweak interaction}
The approximate symmetry with respect to a change in the sign of the isospin (with respect to the Hodge duality) is uniquely defined, but how to extend it to the group $\mathrm{SU}(2)\times\mathrm{U}(1)$, or at least to SU(2)? This can be done in various ways; below, we present the method that seems the most natural.

In this section, we will follow the notations commonly used in the Standard Model and, in particular, we will write coupling constants that are not equal to unity.

Let’s simply add to the existing U(3) group a separate SU(2) gauge group, which acts on two‑dimensional isospin indices as a matrix group.

Using the isospin indices $\alpha,\beta\in\{1,2\}$, the covariant derivative for the SU(2) and U(1) gauge groups takes the form
\bea\nonumber
  \nabla_j \varphi^\alpha&=&\p_j\varphi^\alpha-\I g(\mathcal{W}^\alpha_\beta)_j\varphi^\beta
  -\I g' B_j Q^\alpha_\beta \varphi^\beta=\\
  &=&\p_j\varphi^\alpha
  -\I g\left\{\frac{\mathcal{W}^+_j(T^+{}^\alpha_\beta)+\mathcal{W}^-_j(T^-{}^\alpha_\beta)}{\sqrt2}
             +\mathcal{W}^3_j(T^3{}^\alpha_\beta)\right\}\hat P_{L}\varphi^\beta
  -\I g' B_j Q^\alpha_\beta \varphi^\beta,
\eea
\[
(\mathcal{W}^\alpha_\beta)_j=\mathcal{W}_j^s {T^s}^\alpha_\beta\hat P_L,~~s=1,2,3,\quad
\mathcal{W}^\pm_j = \frac{1}{\sqrt{2}}\left(\mathcal{W}^1_j \mp \I \mathcal{W}^2_j\right),
\quad T^\pm = T^1 \pm \I T^2.
\]
Here, $\hat P_{L}$ is a projector onto the subspace of left‑handed chirality
	(it preserves the left-handed helicities of particles and the right-handed helicities of antiparticles); for spinless fields (the Higgs field), $\hat P_L=\hat 1$.
	$Q=\diag(0, -1)$ for leptons or $Q=\diag(\tfrac23, -\tfrac13)$ for quarks is the electric charge operator (in units of the elementary charge $e$).
	All other types of indices are not shown here.

We can construct a new generator for the group \(\mathrm{U}(1)_\mathrm{Y}\) (hypercharge), which, on the left-handed chirality of the given doublet, is proportional to the identity matrix.
\be
  Y^\alpha_{L\beta}=Q^\alpha_\beta-T^3{}^\alpha_\beta=\frac{\tr Q}{2}\,\delta^\alpha_\beta
  =Y_L\,\delta^\alpha_\beta.
\ee
In accordance with the conventions adopted in the Standard Model, the hypercharge is defined in units of $e$.
We also build a new field $W_j$:
\be
   W^3_j=\mathcal{W}^3_j+\tfrac{g'}{g} B_j=\mathcal{W}^3_j+\tan\theta_W B_j
   =\frac{\mathcal{W}^3_j\cos\theta_W+B_j\sin\theta_W}{\cos\theta_W}, 
   \qquad W^\pm=\mathcal{W}^\pm.
\ee
In the new notation, the covariant derivative for the electroweak interaction gauge group $\mathrm{SU}(2)\times\mathrm{U}(1)$ takes the form
\be
\nabla_j \varphi^\alpha
=\p_j\varphi^\alpha
-\I g\left\{\frac{W^+_j(T^+{}^\alpha_\beta)+W^-_j(T^-{}^\alpha_\beta)}{\sqrt2}
+ W^3_j(T^3{}^\alpha_\beta)\right\}\hat P_{L}\varphi^\beta
-\I g' B_j\underbrace{(Y^\alpha_\beta\hat P_L+Q^\alpha_\beta\hat P_R)}_{Y^\alpha_\beta} \varphi^\beta.
\ee
Here, $\hat P_R=\hat 1-\hat P_L$, and
	$T^1,T^2,T^3,Y$ are the generators of the electroweak interaction group \(\mathrm{SU}(2)\times\mathrm{U}(1)_\mathrm{Y}\).
	The expression $Y^\alpha_\beta=(Y^\alpha_{L\beta}\hat P_L+Q^\alpha_\beta\hat P_R)$ is the hypercharge\footnote{In the literature, another definition of hypercharge is often encountered, corresponding to $2Y$ in our notation.}, which, as in the usual consideration of the electroweak interaction, differs for left- and right-handed chiralities.

We obtained the covariant derivative commonly used in the Standard Model theory for the electroweak group $\mathrm{SU}(2)\times\mathrm{U}(1)_\mathrm{Y}$. Thanks to the gauge invariance with respect to the electroweak group, the renormalizability of the theory is preserved.

Next, one can construct the spontaneous breaking of the electroweak symmetry using the Higgs mechanism in the standard way \cite{Dawson2019}, obtain a third pair of neutral fields using the Weinberg rotation, and reproduce all the related results of the standard model.

We transform the terms of the covariant derivative associated with neutral fields:
\be
  gW^3\hat T^3+g'BY.
\ee
Here, $\hat T^s=T^s\hat P_L$, and we have omitted all the indices and the common factor $-\I$.
	We make the standard substitution:
\be
\begin{aligned}
	B &=& A \cos\theta_W - Z \sin\theta_W, \\
	W^3 &=& A \sin\theta_W + Z \cos\theta_W,\\
	e&=&g\sin\theta_W=g'\cos\theta_W,\\
	Q&=&\hat T^3+Y
\end{aligned}
\ee
and we get
\be
  gW^3\hat T^3+g'BY=eAQ+\frac{g Z}{\cos\theta_W}\left(\hat T^3-Q\sin^2\theta_W\right),
\ee
it gives us the ordinary covariant derivative in terms of physical fields
\be
\nabla_j =
\partial_j
- \I \frac{g}{\sqrt{2}}
\left(
W^+_\mu\hat T^+ + W^-_\mu\hat T^-
\right)
- \I \frac{g}{\cos\theta_W} Z_j
\left(
\hat T^3 - Q \sin^2\theta_W
\right)
- \I e A_j Q.
\ee

Now it is interesting to rewrite the physical fields in terms of our original fields $\mathcal{W}$ and $B$.
\be
\begin{aligned}
	A&=&B\cos\theta_W+W^3\sin\theta_W
	&=&B\cos\theta_W
	+\frac{\mathcal{W}^3\cos\theta_W+B\sin\theta_W}{\cos\theta_W}\sin\theta_W
	&=&\frac{B}{\cos\theta_W}+\mathcal{W}^3\sin\theta_W,\\
	Z&=&-B\sin\theta_W+W^3\cos\theta_W
	&=&-B\sin\theta_W
	 +\frac{\mathcal{W}^3\cos\theta_W+B\sin\theta_W}{\cos\theta_W}\cos\theta_W
	&=&\mathcal{W}^3\cos\theta_W.
\end{aligned}
\ee
Thus, our initial fields $\mathcal{W}$ coincided with the physical fields up to a constant factor:
\be
\nabla_j
=\p_j-\I g\left\{\frac{\mathcal{W}^+_j \hat T^+ +\mathcal{W}^-_j \hat T^-}{\sqrt2}
+ \mathcal{W}^3_j\left(\hat T^3-Q\sin^2\theta_W\right)\right\}
-\I e A_j Q.
\ee

\section{On interaction constants}
Let’s add a term to the covariant derivative that is related to the strong interaction (for the case of one quark, lepton or Higgs field). In terms of physical gauge fields
\be
\nabla_j
=\p_j-\I g\left\{\frac{\mathcal{W}^+_j \hat T^+ +\mathcal{W}^-_j \hat T^-}{\sqrt2}
+ \mathcal{W}^3_j\left( \hat T^3-Q\sin^2\theta_W\right)\right\}
-\I e A_j Q-\I g_s G.
\ee
Or in terms of the original gauge fields
\be
\nabla_j
=\p_j-\I g\left\{\frac{\mathcal{W}^+_j \hat T^+ +\mathcal{W}^-_j \hat T^-}{\sqrt2}
+ \mathcal{W}^3_j \hat T^3\right\}
-\I \frac{g'}{3} B_j(3Q)-\I g_s G.
\ee
Here, $(3Q)$ is the charge operator in units of $e/3$, which is more natural in our approach.
We obtain a triplet of interaction constants: $g, \tfrac{g'}{3}, g_s$.

Let’s write out the standard kinetic term for gauge fields
\be\label{kin1}
\mathcal{L}_{\text{gauge}}
=
-\frac{1}{4} B_{jk} B^{jk}
-\frac{1}{2} \tr\left( \mathcal{W}_{jk} \mathcal{W}^{jk} \right)
-\frac{1}{2} \tr\left( G_{jk} G^{jk} \right).
\ee
In the approach under consideration, the fields $G$ and $B$ need to be combined into a single field $\mathcal{A}$.
	Taking into account \eqref{electro+strong}, we obtain
\be\label{kin2}
 -\frac{1}{2} \tr\left(\mathcal{A}_{jk}\mathcal{A}^{jk} \right)
=-\frac{1}{2} \tr\left( G_{jk} G^{jk} \right)
 -\frac32\tilde B_{jk}\tilde B^{jk}
\ee
Here, $B=\sqrt6\tilde B$, and the field $\tilde B$ is related to the field $\mathcal{A}$ by the equation \eqref{electro+strong} (the tilde is added to distinguish it from the field $B$ in the conventional units).

A new triplet of interaction constants: $g,\sqrt{\tfrac23}g',g_s$.

The coefficient in the kinetic term for the field $B$ can be defined in another way, for example, by using a generator for the field $B$ that is not from the 3‑dimensional representation of the group U(3) (the identity matrix), but from the generator of the 5‑dimensional representation of the group $\mathrm{S}(\mathrm{U}(3)\times\mathrm{U}(2))$, which includes, in addition to the electrostrong interaction, also the weak interaction. The corresponding generator has the form $\tilde Y=\diag(1,1,1,-\tfrac32,-\tfrac32)$. Instead of a triplet in formula \eqref{kin2}, it yields $\tr\tilde Y^2=\frac{15}{2}$. The corresponding redefinition of the field $B=\sqrt{15}\tilde B$ gives another variant of the triplet of interaction constants in the spirit of Grand Unification Theory: $g,\sqrt{\tfrac53}g',g_s$.

\section{Weak interaction}

The sign of the weak isospin is switched using the Hodge duality in color space (see Appendix \ref{sec-dualnost}).
	In this case, it is necessary to use the Levi-Civita symbols $\varepsilon_{ABC}=\varepsilon_{\bullet a\bullet b\bullet c}$ and $\varepsilon^{ABC}=\varepsilon^{\bullet a\bullet b\bullet c}$. Their components coincide with the components of $\varepsilon_{abc}$, but here the balance of charge indices is important: $\bullet\bullet\bullet$ changes the charge by one. We denote such a Hodge duality (direct and inverse) as $\hat *=*_{\bullet\bullet\bullet}$ and $\hat *^{-1}=*^{\bullet\bullet\bullet}$.

We will also need the weak isospin projection operator $T^3$.
\be
  T^3=\frac{\sigma(-1)^k}{2}=\frac{\sigma\hat P_c}{2},
\ee
here, $k$ is the number of group indices of the field; multiplication by $(-1)^k=\hat P_c$ is the inversion operator in color space.
	$\sigma=+1$ for particles and $\sigma=-1$ for antiparticles (with this definition, neutrinos and antineutrinos must be considered different particles).
	$\sigma$ can also be defined as minus helicity (with this definition, a neutrino can be truly neutral and coincide with its antiparticle), but this method is not suitable for the Higgs field.
	So the question of whether a neutrino coincides with its antiparticle remains open. If we assume that a field must be uniquely defined by a set of its indices, then it is preferable to consider that the neutrino and antineutrino are the same particle; however, if we unify the interaction with bosons and fermions, then the neutrino and antineutrino should be considered as different particles.

Let us write the weak interaction exclusively in terms of the group indices of the U(3) group.
	The electric charge indicates that the difference in the number of upper and lower group indices for the gauge $W^\pm$ bosons is equal to $\pm3$. In the simplest case:
\be
  \mathcal{W}^+_j\varepsilon^{ABC}=\mathcal{W}^{ABC}_j=\mathcal{W}^{\bullet a\bullet b\bullet c}_j,\qquad
  \mathcal{W}^-_j\varepsilon_{ABC}=\mathcal{W}_{j\,ABC}=\mathcal{W}_{j\,\bullet a\bullet b\bullet c}.
\ee
Since the $W^\pm$ bosons do not participate in the strong interaction, they must be pseudoscalars with respect to the SU(3) group, i.e., they are antisymmetric with respect to the indices $a, b, c$.

Then, for a single particle with an upper isospin index
\be
  \nabla_j=\p_j
  -\I\left\{\frac{\mathcal{W}^+_j*^{\bullet\bullet\bullet}(\tfrac12- T^3)
           +\mathcal{W}^-_j*_{\bullet\bullet\bullet}(\tfrac12+ T^3)}{\sqrt2}
           +\mathcal{W}^3_j T^3\right\}\hat P_{L}
\ee

% [insertfrag] sec:3gen — Раздел <<Кварки и лептоны трёх поколений>>
\section{Quarks and leptons of three generations\label{sec:3gen}}If we want to describe a larger number of fields corresponding to the three generations of quarks and leptons using completely antisymmetric tensors, the dimensionality of the space must be increased.

We will expand the range of values taken by the group indices: when the index runs through the values 1,2,3, it is the original U(3) group index, and with higher values, it is a \textit{neutral index}, which does not contribute to the charge and does not participate in the electrostrong interaction. If we increase the dimension by 1, then this will not be enough: we will get only two generations (without a neutral index and with a neutral index), so we will start with two additional dimensions.

With two additional dimensions, we obtain a 5‑dimensional space. In a completely antisymmetric tensor in an extended space, the total number of indices is no more than 5, and non‑zero components have no more than three indices from the U(3) group ($A,B,C=1,2,3$) and no more than two neutral indices ($m,n=4,5$).

When counting the number of independent components, a single neutral index $m$ takes on two values and gives rise to two generations of particles, while a pair of neutral indices $m, n$ is uniquely defined up to ordering (4,5 or 5,4) and gives rise to one generation of particles.

A group of transformations acting on extended indices should not mix them. 
	Indices 1,2,3 should still be affected by group U(3), without affecting neutral indices.
	Indices 4,5 must be affected by some other group of matrices.
	This group should not damage the Hodge duality, which means that its matrices should have a unit determinant. Since the new group must preserve the scalar product, its matrices must be unitary. Since we allow superpositions of quarks and leptons of different generations,
	we get the group $\mathrm{SU}(2)_\mathrm{n}$ ($\mathrm{n}$ means ``neutral''). The symmetries of the group $\mathrm{SU}(2)_\mathrm{n}$ should not be confused with the weak gauge symmetry also described by the group $\mathrm{SU}(2)$. The new group is not a gauge group at all (at least so far we do not know the corresponding gauge field).

So we consider tensors with respect to the group $\mathrm{U}(3)\times\mathrm{SU}(2)_\mathrm{n}$.

The table below lists the independent components of completely antisymmetric tensors.

We denote the generations in the table as A, B, C, D because there is no established correspondence between these generations and the generations of quarks and leptons in the Standard Model.

\begin{center}
{
\begin{tabular}{|c|c|c|c|c|}
	\hline
Generations&A&B&C&D\\
	\hline
	\hline
up-type quarks	
	&$u^{AB}$&$u^{AB4}$&$u^{AB5}$&$u^{AB45}$\\
	\hline
down-type quarks
	&$d_{C45}$&$d_{C5}$&$d_{C4}$&$d_{C}$\\
	\hline
	\hline
up-type antiquarks
	&$\bar u_{AB}$&$\bar u_{AB4}$&$\bar u_{AB5}$&$\bar u_{AB45}$\\
	\hline
down-type antiquarks
	&$\bar d^{C45}$&$\bar d^{C5}$&$\bar d^{C4}$&$\bar d^{C}$\\
	\hline
	\hline
neutrinos
	&$\nu$&$\nu^4$&$\nu^5$&$\nu^{45}$\\
	\hline
leptons (negatively charged)
	&$\ell_{ABC45}$&$\ell_{ABC5}$&$\ell_{ABC4}$&$\ell_{ABC}$\\
	\hline
	\hline
antineutrinos
	&$\bar\nu$&$\bar\nu_4$&$\bar\nu_5$&$\bar\nu_{45}$\\
	\hline
leptons (positively charged)
	&$\bar\ell^{ABC45}$&$\bar\ell^{ABC5}$&$\bar\ell^{ABC4}$&$\bar\ell^{ABC}$\\
	\hline
\end{tabular}}
\end{center}

The isospin flip is described by Hodge duality in extended color space (see Appendix \ref{sec-dualnost}).

In the case of the Hodge conjugation (isospin flip), the number of neutral indices before and after the conjugation sums to 2, i.e., the number of neutral indices changes as follows: $0\leftrightarrow2$, $1\leftrightarrow1$.
	In the case of a single neutral index, its value is interchanged, $4\leftrightarrow5$, that is, if the fields of a certain generation with upper indices have a neutral index $m=4$ (or $m=5$), then the corresponding fields with lower indices have a neutral index $n=5$ (or $n=4$).
When the field is conjugated (transition to antiparticles), the upper indices become lower ones and vice versa, without changing their number or values.

We obtained one extra generation of leptons and quarks, but among these four generations, two have identical transformation properties: these are the generations A and D. This prompts us to refine our conditions: quarks and leptons correspond one‑to‑one to antisymmetric tensors \textit{with different transformation properties}.
	This eliminates the extra generation.

After this clarification, neutrinos and antineutrinos do not differ at all: the vector and the covector transform under the same two‑dimensional representation of the group $\mathrm{SU}(2)_\mathrm{n}$ and are converted into each other via the lowering of an index using the two‑dimensional Levi--Civita symbol $\varepsilon_{mn}$.
We obtain the identification of neutrinos and antineutrinos from generations B and C:
\be
   \bar\nu_5=*_2\nu^4,\qquad \bar\nu_4=-*_2\nu^5.
\ee

Thus, the same neutrinos must be the upper component of the isospin doublet for negatively charged leptons and the lower component of the isospin doublet for positively charged leptons.

\textbf{That is, for one neutrino, the left‑handed helicity belongs to generation B, and the right‑handed helicity to generation C; for another neutrino, the left‑handed helicity belongs to generation C, and the right‑handed helicity to generation B.}

Our kinematics requires that all neutrino generations be truly neutral (Majorana), and at the same time requires that only one helicity for particles (which we call the left one) and the opposite helisity for antiparticles participate in the weak symmetry of $\mathrm{SU}(2)_\mathrm{L}$.

If we do not identify fields with identical transformation properties, we are left with four generations of quarks and leptons, with generation A having a truly neutral (Majorana) neutrino, while the other three generations have Dirac neutrinos.

\subsection{The case of SU(3) neutral group}If we increase the dimensionality of the extended color space beyond 5 by adding additional values of neutral indices, the number of generations will increase.

Let us consider, for example, three additional dimensions and the neutral group $\mathrm{SU}(3)_\mathrm{n}$. We will obtain
	one generation without neutral indices, three generations with one neutral index, three generations with two neutral indices (cannot be identified with the generation with one neutral index, since in one case the representation is $\mathbf{3}$, and in the other $\mathbf{\bar 3}$), one generation with three neutral indices (can be identified with the generation without neutral indices). So we get either 8 generations with one Majorana neutrino (without identification) or 7 generations with 7 Majorana neutrinos, 6 of which are part of isospin doublets with leptons and antileptons of different generations.
\[
  \bar\nu_{12}=*_3\nu^3,\quad
  \bar\nu_{23}=*_3\nu^1,\quad
  \bar\nu_{31}=*_3\nu^2,\quad
  \bar\nu_1=*_3\nu^{23},\quad
  \bar\nu_2=*_3\nu^{31},\quad
  \bar\nu_3=*_3\nu^{12}.
\]

If we increase the dimensionality of the extended color space beyond 5 by adding additional values of neutral indices, the number of generations will increase.

Let us consider, for example, three additional dimensions and the neutral group $\mathrm{SU}(3)_\mathrm{n}$. We will obtain
	one generation without neutral indices, three generations with one neutral index, three generations with two neutral indices (cannot be identified with the generation with one neutral index, since in one case the representation is $\mathbf{3}$, and in the other $\mathbf{\bar 3}$), one generation with three neutral indices (can be identified with the generation without neutral indices). So we get either 8 generations with one Majorana neutrino (without identification) or 7 generations with 7 Majorana neutrinos, 6 of which are part of isospin doublets with leptons and antileptons of different generations.
\[
  \bar\nu_{12}=*_3\nu^3,\quad
  \bar\nu_{23}=*_3\nu^1,\quad
  \bar\nu_{31}=*_3\nu^2,\quad
  \bar\nu_1=*_3\nu^{23},\quad
  \bar\nu_2=*_3\nu^{31},\quad
  \bar\nu_3=*_3\nu^{12}.
\]

\subsection{Quarks and leptons of three generations. Alternative descriptions}The description constructed above, even for the case of three generations, is not the only one, even if we use the symmetry $\mathrm{U}(3)\times\mathrm{SU}(2)_\mathrm{n}$. For example, we can keep the previous 3‑dimensional color space and distinguish the generations using a symmetric pair of upper two‑dimensional neutral indices. Then, with respect to the group $\mathrm{SU}(2)_\mathrm{n}$, we will obtain a three‑dimensional representation, and since, under conjugation, upper indices are lowered using $\varepsilon_{mn}$, we get
\[
  \bar\nu_{11}=\nu^{22},\quad \bar\nu_{22}=\nu^{11},\quad \bar\nu_{12}=-\nu^{21}.
\]
That is, just as in the previous section, we have three Majorana neutrinos, and for two of them, the left‑handed and right‑handed helicities belong to different generations.

From a physics perspective, these two descriptions are indistinguishable, as they yield the same predictions regarding Majorana neutrinos, and everything else is completely symmetric across generations.

As long as neutral indices remain just numbers, we cannot expect anything more.
	As far as we know, the only things that distinguish generations of quarks and leptons are the masses of the particles and the rotation angles of the mass states of up-type and down-type quarks and leptons relative to each other.
	These parameters are related to the interaction with the Higgs field (Yukawa matrices), so as long as our classification of generations does not allow us to reduce the number of adjustable parameters in the Yukawa matrices, it remains an almost arbitrary assumption.

The description constructed above, even for the case of three generations, is not the only one, even if we use the symmetry $\mathrm{U}(3)\times\mathrm{SU}(2)_\mathrm{n}$. For example, we can keep the previous 3‑dimensional color space and distinguish the generations using a symmetric pair of upper two‑dimensional neutral indices. Then, with respect to the group $\mathrm{SU}(2)_\mathrm{n}$, we will obtain a three‑dimensional representation, and since, under conjugation, upper indices are lowered using $\varepsilon_{mn}$, we get
\[
  \bar\nu_{11}=\nu^{22},\quad \bar\nu_{22}=\nu^{11},\quad \bar\nu_{12}=-\nu^{21}.
\]
That is, just as in the previous section, we have three Majorana neutrinos, and for two of them, the left‑handed and right‑handed helicities belong to different generations.

From a physics perspective, these two descriptions are indistinguishable, as they yield the same predictions regarding Majorana neutrinos, and everything else is completely symmetric across generations.

As long as neutral indices remain just numbers, we cannot expect anything more.
	As far as we know, the only things that distinguish generations of quarks and leptons are the masses of the particles and the rotation angles of the mass states of up-type and down-type quarks and leptons relative to each other.
	These parameters are related to the interaction with the Higgs field (Yukawa matrices), so as long as our classification of generations does not allow us to reduce the number of adjustable parameters in the Yukawa matrices, it remains an almost arbitrary assumption.

\section{Conclusion}

We have constructed the kinematics of the Standard Model in the language of the U(3) group and demonstrated its connection with the standard kinematics in the language of the U(1)\(\times\)SU(2)\(\times\)SU(3) group. In this way, we can avoid rebuilding the entire structure of the Standard Model: we have only described it in a different language.
	
This resolves the issues
\begin{itemize}
	\item quantization of electric charge,
	\item fractional charges of quarks,
	\item the emergence of the gauge group $\mathrm{SU}(3)\times\mathrm{SU}(2)\times\mathrm{U}(1)$ from the group U(3).
\end{itemize}
The following issues are reformulated
\begin{itemize}
%	\item проблема Великого объединения (теперь в связи с равенством электромагнитной и сильной константой взаимодействия),
	\item the confinement problem,
	\item electroweak symmetry and its breaking.
\end{itemize}

%\ruen{В следующей статье мы обсудим расширения построенного нами формализма, включающие естественное описания трёх поколений кварков и лептонов.}
%{In the next article, we will discuss the extensions of the formalism we have developed, which include a natural description of the three generations of quarks and leptons.}

\section*{Acknowledgements}

The author is grateful to Z.V. Khaydukov for discussing charge quantization and for the questions that prompted the author to develop the problem further.

\section*{AI disclosure}
While working on the article, AI was used as a tool for semantic search and to produce a preliminary draft of English translation. The original Russian text was written and typeset entirely by the author. The English translation was fully reviewed, edited, and verified by the author. All formulas in both versions were written and typeset by the author without AI assistance.

\appendix
\appendixpage
\addcontentsline{toc}{section}{Appendix}

\section{Hodge duality in color space\label{sec-dualnost}}

Color space is three‑dimensional, so almost everything we know about antisymmetric tensors and Hodge duality in three‑dimensional Euclidean space transfers to the case of color space.

Consider the completely antisymmetric tensor $\Omega_{ABC}=\Omega_{123}\varepsilon_{ABC}$.
	Here, the completely antisymmetric Levi-Civita symbol $\varepsilon_{ABC}$ is defined by the condition $\varepsilon_{123}=1$. In three‑dimensional space, it has a single independent component $\Omega_{123}$, which, when the coordinates are changed, transforms by multiplying by the determinant of the Jacobian matrix:
\[
  \Omega_{1'2'3'}=\Omega_{ABC}\frac{\p x^A}{\p x^{1'}}\frac{\p x^B}{\p x^{2'}}\frac{\p x^C}{\p x^{3'}}
  =\Omega_{123}\varepsilon_{ABC}\frac{\p x^A}{\p x^{1'}}\frac{\p x^B}{\p x^{2'}}\frac{\p x^C}{\p x^{3'}}
  =\Omega_{123}\det\frac{\p x}{\p x'}.
\]
When changing coordinates in color space, the Jacobian matrix is an element of the group U(3), and its determinant is an element of the group U(1).

Similarly, a completely antisymmetric contravariant tensor is transformed, through the inverse determinant:
\[
\Omega^{1'2'3'}=\Omega^{123}\det\frac{\p x'}{\p x}.
\]

It turns out that the Levi-Civita symbols $\varepsilon_{ABC}$ and $\varepsilon^{ABC}$ (set invariantly with respect to the choice of basis, $\varepsilon_{123}=\varepsilon^{123}=1$) behave like tensors with respect to transformations from the group SU(3), but with respect to transformations from the group U(3), their behavior differs from the tensor behavior by the determinant belonging to the group U(1). Objects that behave in this way will be called pseudotensors\footnote{By analogy with the terminology for the group O(3), when a pseudotensor after a transformation differs from a tensor by the determinant of the transformation. But for the group O(3), the determinant is always equal to $\pm1$, while for the group U(3), the determinants fill the unit circle — the group U(1).}.

The direct Hodge duality $\hat *$ transforms an antisymmetric tensor with upper indices into an antisymmetric tensor with lower indices:
\bean
  \nu &\to&(\hat *\nu)_{ABC}=\frac1{0!}\,\varepsilon_{ABC}\,\nu,\\
  \bar d^A &\to&(\hat *\bar d)_{BC}=\frac1{1!}\,\varepsilon_{ABC}\bar d^{A},\\
  u^{AB} &\to&(\hat *u)_C=\frac1{2!}\,\varepsilon_{ABC}u^{AB},\\
 \bar e^{ABC} &\to&\hat *\bar e=\frac{1}{3!}\,\varepsilon_{ABC}\bar e^{ABC}.
\eean

The inverse Hodge dual ($\hat *^{-1}$) is defined similarly, but it acts on antisymmetric tensors with lower indices and uses $\varepsilon^{ABC}$.
\[
 d_A \to (\hat *^{-1} d)^{BC}=\frac1{1!}\,\varepsilon^{ABC} d_{A},
\]

In this work, we distinguish between two types of duality: $\hat *$ and $\hat *^{-1}$ use $\varepsilon_{ABC}=\varepsilon_{\bullet a\bullet b\bullet c}$ and $\varepsilon^{ABC}=\varepsilon^{\bullet a\bullet b\bullet c}$, whereas $*$ and $*^{-1}$ use $\varepsilon_{abc}$ and $\varepsilon^{abc}$.
	Both dualities correspond to the same transformation of the components; only the interpretation of this transformation differs: $\hat *$ and $\hat *^{-1}$ transform one field into another field that differs in the sign of the weak isospin, while $*$ and $*^{-1}$ change the representation of the same field. This difference is reflected by the charge indices $\bullet$, which do not affect the components of the field but are taken into account in the balance of indices and influence how the covariant derivative acts on the field.

Sometimes (when it is not clear what the conjugation acts upon), we will write the charge indices next to the duality symbol: $\hat *= *_{\bullet\bullet\bullet}$ and $\hat *^{-1}=*^{\bullet\bullet\bullet}$ (the hats and the minus one power are redundant when charge indices are present, and therefore they are not written).

% [insertfrag] sec-dualnost — Раздел <<Ходжевская дуальность в расширенном цветном пространстве>>
\section{Hodge duality in extended color space\label{sec-dualnost}}The extended color space is five-dimensional, with three dimensions corresponding to the color space and and two to the neutral space.

Since we are considering only transformations from the group $\mathrm{U}(3)\times\mathrm{SU}(2)_\mathrm{n}$, the color and neutral components never mix, and the Hodge duality operation in the extended color space can be viewed as a combination of two separate dualities: 3‑dimensional Hodge duality in the color space and 2‑dimensional Hodge duality in the neutral space.

\subsection{Hodge duality in neutral space\label{ssec-dualnost2}}In the neutral space, the indices $m,n$ take on the values 4 and 5, since the values 1, 2, 3 are reserved for the color indices.

In two-dimensional space, the Levi-Civita symbol $\varepsilon_{mn}$ has only one independent component, \mbox{$\varepsilon_{45}=+1$}. With respect to transformations from the group $\mathrm{SU}(2)_\mathrm{n}$, the Levi-Civita symbol is a tensor.

The direct Hodge duality $*_2$ transforms an antisymmetric tensor with upper indices into an antisymmetric tensor with lower indices:
\bean
\nu &\to&(*_2\nu)_{mn}=\frac1{0!}\,\varepsilon_{mn}\,\nu,\\
\nu^m &\to&(*_2\nu)_{n}=\frac1{1!}\,\varepsilon_{mn}\nu^m,\\
\nu^{mn} &\to&(*_2\nu)=\frac1{2!}\,\varepsilon_{mn}\nu^{mn}.
\eean
The inverse Hodge duality ($*_2^{-1}$) is defined similarly, but it acts on antisymmetric tensors with lower indices and uses $\varepsilon^{mn}$.
\bean
\nu &\to&(*_2^{-1}\nu)^{mn}=\frac1{0!}\,\varepsilon^{mn}\,\nu,\\
\nu_n &\to&(*_2^{-1}\nu)^{m}=\frac1{1!}\,\varepsilon^{mn}\nu_n,\\
\nu_{mn} &\to&(*_2^{-1}\nu)=\frac1{2!}\,\varepsilon^{mn}\nu_{mn}.
\eean
\end{document}